\documentclass[sigconf]{acmart}
\AtBeginDocument{%
  }

\usepackage{afterpage}
\usepackage{makecell}

\newlength{\onecolumnfigwidth}
\copyrightyear{2027}
\acmYear{2027}
\setcopyright{cc}
\setcctype{by}
\acmConference[CHI '27]{Proceedings of the 2027 CHI Conference on Human Factors in Computing Systems}{May 10--14, 2027}{Pittsburgh, PA, USA}
\acmBooktitle{Proceedings of the 2027 CHI Conference on Human Factors in Computing Systems (CHI '27), May 10--14, 2027, Pittsburgh, PA, USA}
\acmDOI{10.1145/3856830.3877126}
\acmISBN{979-8-4007-3071-9/2027/05}

\begin{document}

\title{A Descriptive Framework for Characterizing Causal Visualizations}

\author{Muxing Chen}
\email{chen.muxin@northeastern.edu}
\orcid{0009-0001-5113-299X}
\affiliation{%
  \institution{Northeastern University}
  \city{Boston}
  \state{Massachusetts}
  \country{USA}}

\author{Paolo Ciuccarelli}
\email{p.ciuccarelli@northeastern.edu}
\orcid{0000-0001-5831-5660}
\affiliation{%
  \institution{Northeastern University}
  \city{Boston}
  \state{Massachusetts}
  \country{USA}}

\author{Enrico Bertini}
\email{e.bertini@northeastern.edu}
\orcid{0000-0002-9932-0551}
\affiliation{%
  \institution{Northeastern University}
  \city{Boston}
  \state{Massachusetts}
  \country{USA}}

\renewcommand{\shortauthors}{Chen et al.}

\begin{abstract}
  Causal visualizations---visual representations that invite causal interpretations---merit closer examination, given the significant number observed on social media and their potential effects on decision-making. To provide a structural understanding of such visualizations, this paper develops a descriptive framework through a qualitative content analysis of Twitter posts containing charts that convey causality. The framework specifies argumentation components and their features to characterize different types of causal arguments expressed through charts. It also captures how different argumentation elements are conveyed through graphical and textual chart components. Next, we use this framework to classify a collection of real-world visualizations, demonstrating the myriad ways in which causality may be visually communicated in practice. By identifying elements that elucidate visualizations' argumentation and chart configurations for causal communication, our work enables a more systematic analysis and evaluation of causal visualizations, supports more informed chart design for causal communication, and opens avenues for future research. 
\end{abstract}



\begin{teaserfigure}
 \includegraphics[width=\textwidth]{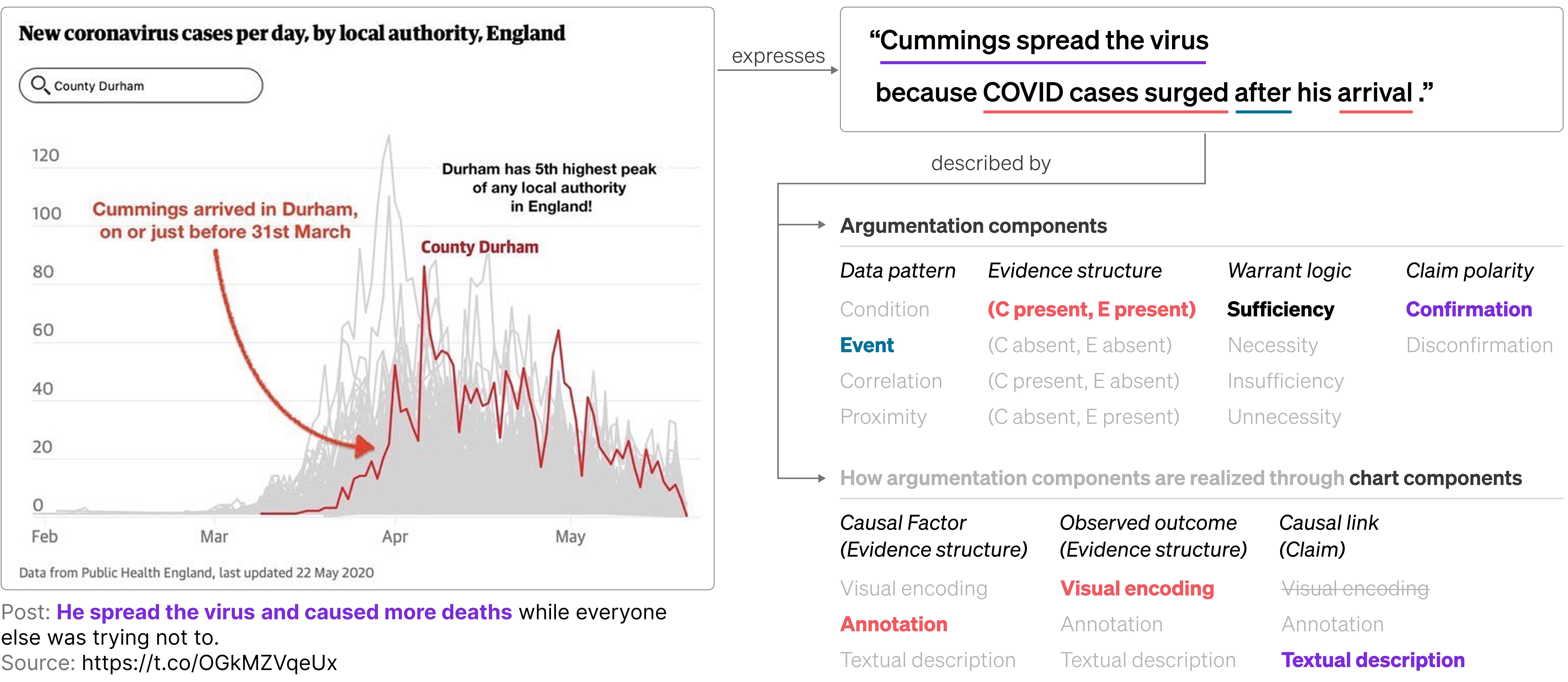}
  \caption{A causal visualization from Twitter (left), the causal argument it suggests (top right), and its description using the dimensions of the proposed framework (bottom right). The framework characterizes causal arguments conveyed through charts in terms of features of argumentation components---evidence types (data patterns and evidence structures), warrant logics, and claim polarities---and captures how three types of chart components express these elements. In this example, the post makes a confirmatory claim that Cummings spread the virus, based on the observation that COVID-19 cases surged after his arrival in Durham---an event data pattern with a joint-presence evidence structure. Colors in this figure are used to link related elements across the chart, the argument, and items in our framework. For instance, the color red links visual depictions in the chart with their corresponding verbal expressions in the argument and associated items in the descriptive framework.}
  \Description{A figure illustrating how a causal visualization can be described using dimensions of the proposed framework. On the left, a line chart shows new COVID-19 cases over time in Durham, England. An arrow points to the position on the line corresponding to March 31, with a textual label “Cummings arrived in Durham on or just before March 31.” The chart comment reads, “Cummings spread the virus and caused more deaths.” At the top right, a callout box presents the causal argument conveyed by the chart: “Cummings spread the virus because COVID-19 cases surged after his arrival.” At the bottom right, the dimensions of the framework are laid out in a table format, with bold text highlighting the features relevant to the chart and the causal argument it conveys.}
  \label{fig:teaser}
\end{teaserfigure}


\maketitle

\section{Introduction}
Data visualizations are used to depict observed phenomena of interest by transforming numbers into perceivable patterns and trends. While patterns and trends are often used to communicate the recorded history of a given phenomenon or the current state of the world, they are also used, through inference, to generate knowledge that extends beyond specific facts encoded into the data. Of the many types of inferences one can derive from data (e.g., descriptive, predictive, and causal), causal inference is especially consequential, as it alone answers questions about what would happen as a result of our decisions~\cite{pearl2009causality, hernan2019second}. Establishing, through evidence, that a given effect stems from a given cause is the basis for understanding how our world works and, crucially, taking action to obtain desirable outcomes~\cite{pearl2018book}.

Establishing reliable causal relationships from data is the main focus of causal inference, a rigorous and vibrant area of statistics and computer science, and the cornerstone of many scientific endeavors~\cite{pearl2009causality, imbens2015causal}. The same impetus behind causal inference, though with much less rigor, is evident in its more informal use in data visualization, where charts are often used to implicitly or explicitly suggest a causal relationship. For example, a local newspaper with a favorable bias toward an administration may publish a chart showing that after the implementation of a new policy, unemployment decreased, and thus suggest that the new policy is the cause of the observed trend, when in fact the trend may be due to other factors, such as the arrival of a new, large regional employer or seasonal effects. Such informal causal arguments are problematic because they lack the methodological guardrails of more rigorous approaches and can at the same time be highly persuasive and fundamentally wrong.

In this paper, we define \textit{causal visualizations} as graphical representations of data, alone or with annotations and textual descriptions, that depict the association between two or more variables and invite a causal reading of their relationship. We focus on common types of charts, which people encounter more often~\cite{battle2018beagle, rice2026baseline} and which are more likely to influence public opinion~\cite{holder2024polarizing}, rather than diagrammatic representations often used to depict causal structures among variables, such as directed acyclic graphs (DAGs)~\cite{greenland1999causal}.

Prior studies have examined questionable causal relationships or conclusions prompted by visualizations~\cite{mcnutt2020surfacinga, lisnic2023misleading} and a set of factors that influence causal perception in visualizations~\cite{xiong2023seeing, wang2025causal, xiong2020illusion}. However, our field still lacks a structural understanding of causal visualizations. While prior work has identified specific chart configurations that suggest causal relationships~\cite{lisnic2023misleading}, it has failed to enumerate the many chart configurations and types of causal claims that can be found in visualizations.

For this reason, we have identified the need to develop a framework capable of (1) structurally breaking down causal visualizations into components that can be studied separately; (2) providing a common language to describe features of each component; (3) creating new evaluation approaches and tools; (4) designing more effective solutions to communicate causality; and (5) fostering critical thinking and data literacy skills. Without such a framework and a better understanding of how causal visualizations work, we lack the tools to improve on the inaccurate and often misleading ways this type of information is communicated.

To address this need, our proposed solution characterizes both the distinct causal messages conveyed by causal visualizations (i.e., what they communicate) and the various chart configurations---combinations of chart components---used to convey these messages (i.e., how they communicate). One part of this framework analyzes causal messages through the lens of argumentation, in which an argument consists of a claim, data (or evidence), and the inferential move that connects the data to the claim~\cite{toulmin2003uses}. Our framework describes features of each of these three argumentation components, specifically, the \textbf{data pattern} (different data types of the causal factors), \textbf{evidence structure} (different combinations of the presence and absence of causes and effects), \textbf{claim polarity} (confirmatory versus disconfirmatory claims), and \textbf{warrant logic}, which reveals how the evidence supports the claim in terms of sufficiency, necessity, insufficiency, and unnecessity. The second part of the framework identifies three chart components—\textbf{visual encodings}, \textbf{annotations}, and \textbf{textual descriptions}—and describes how they contribute to communicating causal arguments, either individually or synergistically. 

We derived our framework inductively, from analyzing real-world, informal causal arguments made with charts, and deductively, from statistical, psychological, and philosophical literature on causal inference. For the first step, we used COVID-19 Twitter posts with charts, collected by Lisnic et al.~\cite{lisnic2023misleading} and marked by their study as containing causal reasoning. We used this collection both to develop the framework through inductive coding and to describe how causal arguments are made "in the wild."

The rest of the paper is organized as follows. Section~\ref{sec:related-work} reviews prior work on causality in visualization and the theoretical foundations of causal inference. Section~\ref{sec:method} describes the iterative process we followed to derive the framework. Section~\ref{sec:framework} walks through the dimensions of the proposed framework in detail. Section~\ref{sec:causal-vis-in-the-wild} reports the results of applying the framework to the COVID-19 collection, characterizing how causal arguments distribute across the framework's dimensions. Section~\ref{sec:discussion}-\ref{sec:conclusions} present the discussion, limitations, and conclusions.

\section{Background}
\label{sec:related-work} 
    To situate our work within a broader context, we provide a high-level overview of the main problems and approaches in causal inference, psychological findings on how people draw causal conclusions from evidence, and factors that influence how viewers perceive causality in charts.

    \subsection{Causal inference from data}

    Causal inference involves judging whether particular interventions, treatments, or other actions of interest lead to specific outcomes~\cite{hernan2020causal, illari2014causalitya}. In practice, this judgment rests on inferences drawn from observed associations in the data. Two broad approaches are available, distinguished by how the data are produced. Experimental data come from studies in which the researcher controls the conditions under which the putative cause is administered and randomly allocates units to groups, making it unlikely that other factors could explain any difference in outcomes. Observational data, by contrast, record a phenomenon as it unfolds, without intervention or randomization. Because the groups being compared are formed by circumstance rather than by design, they may differ in ways beyond the putative cause, and any of those differences may be responsible for the observed outcome, a problem known as confounding~\cite{illari2014causalitya, hernan2020causal}.
        
    Observational data are nonetheless indispensable. Ethical and practical constraints place many questions beyond the reach of experiments, and researchers must work with the data that circumstances make available~\cite{susser1991what}. Most recorded data, moreover, come not from controlled studies but from administrative, commercial, and institutional record-keeping. Discarding such data a priori would mean forgoing most of what we can learn about phenomena that cannot be experimented on. For this reason, scientists and philosophers have developed numerous approaches to address the problem of causal inference from observational data systematically.
    
    In the mid-nineteenth century, Mill developed a series of heuristics to test and eliminate hypothesized causes~\cite{mill1865system, susser1973causal}. He proposed five induction methods covering the presence or absence of causes and effects as well as concomitant variations. For example, he proposed the method of ``agreement,'' which holds that if a certain factor among a set of factors appears whenever the phenomenon occurs, that factor is likely the cause.
    
    In 1965, Hill proposed a set of viewpoints to reason about whether an observed association could be interpreted as causal~\cite{hill1965environment}. The principles include, for example, \textit{strength} (how strong the observed association is), \textit{consistency} (whether the same association is observed repeatedly across different conditions and populations), and \textit{temporality} (whether the effect is always observed after the cause). Hill's principles have been extensively applied to evaluate hypothesized causal relationships in epidemic studies \cite{rothman2005causation, olsen2019causal, shimonovich2022causal}, yet he himself cautioned that ``\textit{None of my nine viewpoints can bring indisputable evidence for or against the cause-and-effect hypothesis and none can be required as a \textit{sine qua non}}''~\cite{hill1965environment}.
    
    In more recent years, scientists have developed causal models to specify, mathematically or graphically, variables of interest, their structural relationships, and how changes in some variables may causally affect others~\cite{pearl2018book, hernan2020causal}. These models include the \textit{potential outcomes framework}~\cite{rubin1974estimating, rubin2005causal}, which offers a mathematical, counterfactual language for defining causal effects in terms of outcomes under possible interventions; \textit{causal graphs}~\cite{pearl1995causal, greenland1999causal}, which graphically represent assumptions about causal structures among relevant variables and help determine which variables should or should not be adjusted for in estimating a causal effect; \textit{structural equation models}~\cite{duncan1975introduction, tarka2017overview}, which mathematically specify how a variable responds to its direct causal variables, and \textit{structural causal models}~\cite{pearl2009causality, pearl2009causal}, which provide a unified framework that brings together the above three. When a set of assumptions is satisfied~\cite{rothman2021modern, hernan2020causal}, these models make it possible to estimate causal effects and answer ``how'' questions (How can we produce $E$?) and ``what if'' questions (What would $E$ have been if $C$ had been different?)~\cite{pearl2018book}.

    Most data visualizations found in the wild present observational rather than experimental data. These visualizations typically depict relationships between a putative cause and an effect in evocative and informal ways, without special attention to the danger of implying causality from the observed evidence. The Twitter collection of COVID-19 charts assembled by Lisnic et al.~\cite{lisnic2023misleading}, in which charts are often used to communicate ungrounded causal relationships, is a notable example of this problem. While there is a large body of accumulated knowledge about how to reason about causal inference from data, comparatively little research focuses specifically on causal visualizations.

    \subsection{How people process causal information conveyed by charts}
    \label{sec:how-people-process-causal-information}

    Psychological research has documented several tendencies in how people draw causal conclusions from evidence. For example, people generally tend to jump to conclusions~\cite{kuhn2007jumping, blanco2018illusion, blanco2026thinking}, and rarely continue looking for other, potentially more plausible explanations once the presented evidence appears to support a causal claim~\cite{moreno-fernandez2021tendency}, even when that evidence is insufficient (e.g., when a chart depicts only a single observation). 
        
    People are also inclined to give unequal weight to different types of evidence. Causal visualizations typically present covariation (or contingency) information as evidence, that is, combinations of \textit{presence} and \textit{absence} of a causal factor ($C$) and an outcome ($E$). Across several studies, findings converge on the same relative weighting of these combinations: ($C$, $E$) $>$ ($C$, $\neg\; E$) $>$ ($\neg\; C$, $E$) $>$ ($\neg\; C$, $\neg\; E$)~\cite{wasserman1990contributions, levin1993multiple}. Follow-up studies further proposed hypotheses to explain this ordering~\cite{mandel1998integration, mandel2009weightinga}, and to account for differences in how the four combinations are weighted for judging generative versus preventive causal relationships~\cite{mandel2009weightinga}. For judging generative relationships (e.g., ``the virus causes the illness''), the same ordering is observed. In contrast, for judging preventive relationships (e.g., ``the antiviral prevents the illness''), the ordering shifts to ($C$, $\neg\; E$) $>$ ($C$, $E$) $>$ ($\neg\; C$, $\neg\; E$) $>$ ($\neg\; C$, $E$)~\cite{mandel2009weightinga}. Mandel and Vartanian explained these asymmetries by the \textit{positive hypothesis test}, whereby people tend to seek evidence in which the hypothesized cause is present, and the \textit{positive target test}, whereby people tend to seek evidence in which the target effect is present for generative causal relationships but absent for preventive ones~\cite{mandel2009weightinga}. 

    Interestingly, some studies show that these quick judgments can be mitigated with specific interventions. For example, when visualizations are equipped with alternative explanations of the same evidence they can induce \textit{cue competition}, an effect by which people discount the causal efficacy of the focal cause and consider all the available alternative explanations~\cite{vanhamme1993cue, schustack1981evaluation}. This effect of cue competition may offer a promising design solution to mitigate hasty causal thinking~\cite{vadillo2012fighting}.
    
    At times, causal charts may present information about mechanism, explaining how the hypothesized cause actually produces the observed outcome~\cite{russo2007interpreting, johnson2017causal, illari2014causalitya}. Evidence shows that when this information is available it can either make a causal explanation more plausible~\cite{spellman2001how, koslowski1996theory}, or induce the viewer to reject the relationship suggested by the data when the two pieces of information conflict~\cite{ahn1995role, koslowski1996theory}. Notably, the inclusion of mechanism information can also backfire. When people are unfamiliar with a domain, the mere presence of mechanism information, even if irrelevant, may inflate the perceived plausibility of a claim~\cite{weisberg2008seductive, hopkins2016seductive}.

    Taken together, these psychological findings offer insights into how people may process information involved in causal reasoning, and may inform the design of causal charts. However, these findings derive from experimental settings that differ from chart reading, and it remains unclear to what extent they generalize to causal reasoning with charts. 

    It is also worth noting that viewers do not simply receive information passively from charts. They may choose not to engage with charts because of low receptivity to data~\cite{he2023enthusiastic}, or a lack of personal relevance~\cite{peck2019data}. When they do engage, they may selectively attend to particular visual patterns~\cite{bearfield2024same}, question the evidence when they notice inconsistencies within a chart~\cite{mayr2019trust}, evaluate the trustworthiness of the chart~\cite{elhamdadi2024vistrust}, and reconcile their pre-existing beliefs with what the chart shows~\cite{markant2023when, wang2026contextualization, pandey2014persuasive}.

    \subsection{Visualization and causal perception}
    The study of how visualizations can induce erroneous interpretations in viewers has a long history in statistics and visualization~\cite{huff1993how}. Visualization has traditionally focused more on how specific graphical choices, such as the truncated axis, can lead to misperception of the reality described by a dataset~\cite{pandey2015how, szafir2018good}. However, more recent studies have examined how visualization can induce reasoning errors stemming from choices that go beyond visual representation~\cite{mcnutt2020surfacinga, lo2022misinformed, ge2023calvi, lisnic2023misleading, ge2024vframer}. Interestingly, some more recent studies also identify reasoning errors related to causality, even though they do not focus exclusively on this problem~\cite{lisnic2023misleading}.

    More specific to the problem we address here is recent experimental work on understanding factors that influence the perception of causality in visualization. Below we summarize some of the main findings:
    
    (1) \textbf{Prior beliefs}. Readers' prior beliefs about causal relationships affect their perception of causality when they are exposed to a visualization. Wang et al. studied the perception of causal relationships before and after being exposed to a chart and found that the strength of prior beliefs modulates perception of causality~\cite{wang2025causal}. More specifically, stronger priors are associated with stronger perceived causal relationships. Xiong et al. also found that prior beliefs can have an impact on the perceived strength of association between two variables~\cite{xiong2023seeing}. A follow-up study by Wang et al. found that when causal priors are strong, readers tend to interpret a given association as causal, whereas when their priors are weak, they tend to focus on more generic patterns. In the same study, the authors identified two reasoning strategies. When prior and observed evidence align, readers accept the observed pattern and enrich the interpretation with their knowledge. When they do not align, readers tend to explain away the discrepancy by mentioning limitations in the presented evidence~\cite{wang2026contextualization}.  
    
    (2) \textbf{Chart type.} Wang et al. studied how strongly different types of charts suggest causal associations between two variables (tested across different degrees of association) and found that bar charts and line charts lead to a heightened perception of causality than scatter plots~\cite{wang2025causal}. In a similar study, Xiong et al. found an equivalent effect: bar charts elicited stronger support for causal interpretations than line charts and scatter plots~\cite{xiong2020illusion}. Their study further examined the effects of aggregation level and found that higher aggregation levels (fewer bins or groups) led to stronger perceptions of causality across all visualization types.
    
    (3) \textbf{Interaction.} Alhakamy et al. found that participants who performed embodied interactions (interacting with visualizations using full-body movement) showed greater agreement on causal statements (e.g., "Increased fertilizer consumption causes an increase in the number of threatened fish species"), compared to those who did not~\cite{alhakamy2021show}.
    
    (4) \textbf{Text.} Textual warnings, such as ``correlation is not causation'' can lead participants to process causal claims more cautiously \cite{law2021causal}. As another example, textual descriptions accompanying charts can improve the accuracy of causal judgments compared with visualizations alone \cite{choudhry2021once}.

    While all these studies address the effects of \textit{specific} design aspects on causal interpretation, we still lack a more systematic examination of what constitutes a causal visualization and what elements play a role in constructing a causal argument. The work we present here takes a step back from these specific studies and focuses on the big picture, aiming to (1) provide a language to describe causal visualizations, and (2) enable a more systematic examination of the elements that play a role in the perception of causal effects.

\section{Method}
\label{sec:method}

To characterize how causal arguments are conveyed using data visualizations, we conducted a \textit{qualitative content analysis}~\cite{schreier2012qualitative}, employing both top-down and bottom-up approaches to iteratively develop a deeper understanding of causal visualizations, ultimately resulting in a descriptive framework. 

In the first stage, we started the work by adopting the idea introduced in the third author's visualization newsletters~\cite{bertini2023implied, bertini2025illusion}, in which visualizations are categorized according to what type of causal relationship they depict. To investigate the validity of the patterns, we adopted the dataset curated by Lisnic et al. in the context of their research on misleading visualization~\cite{lisnic2023misleading}. The original dataset contains 9,958 COVID-19 examples extracted from Twitter, each including at least one chart and a tweet message, and we filtered it down to a subset of 691 examples annotated by the authors as containing causal reasoning issues. We first reviewed the collection top-down to see how well the four data patterns described the examples and whether any additional patterns existed. During this initial exploration, we realized that the data patterns did not uniquely identify the type of causal argument authors wanted to deliver (e.g., mask mandates work vs. they fail) and, conversely, that apparently different charts could convey similar messages (a line chart and a bar chart can convey the same message about whether masks work or not).

In the second stage, initial findings from the previous stage led us to formulate a preliminary coding scheme for a more systematic examination of the collection. We coded each example by considering its image and accompanying post text as a whole, based on three factors: (1) whether the example indicated causality, and, if so, whether the evidence linked an intervention with the presence or absence of an effect, (2) the type of data pattern, and (3) the chart type. After randomly selecting and coding a first small batch of 40 items, we encountered cases that we could not tag with the values of our first factor, because we had assumed the presence of an intervention as a causal factor but not its absence. For example, we could not tag the message, "COVID-19 cases dropped in Sweden with no lockdown." In the first refinement, we therefore added the code for cases presenting the absence of an intervention together with the presence of an effect. In the second round, we coded 77 examples, with the previous 40 included, and spotted more cases we could not describe, namely cases that presented the absence of an effect together with the absence of an intervention. For example, we could not tag the message, "The curve of case numbers didn’t stay flat after lifting restrictions." In the third and final round, we coded 151 examples, including the previous 77, and found no cases that couldn't be described by our scheme. At this point, we concluded the iterative coding aimed at refining the framework bottom-up.

In parallel with the third round of coding, we searched for literature that could help us formalize our ideas further. Over the course of coding, we observed that most examples either confirmed or disconfirmed a relationship between variables, and that each claim was correspondingly backed by the four types of observations captured in our scheme. Schustack and Sternberg~\cite{schustack1981evaluation} conceptualized these types of observations as evidence for or against the sufficiency or necessity of a causal factor in producing an outcome, and therefore as evidence that confirms or disconfirms a hypothesized causal relationship. These concepts around evidence, claim, and argumentative moves further led us to bring in Toulmin's classic model~\cite{toulmin2003uses} and develop a new characterization to cover causal arguments based on charts. These efforts resulted in the argumentation components of our framework, which characterize different causal arguments conveyed by causal visualizations (see details in Section~\ref{sec:argumentation-components}). 

After identifying the argumentation components, we held several rounds of discussions about how arguments are expressed through chart components. Based on the 151 coded examples, we identified three types of chart components and inductively derived how each contributes to conveying the argument presented in the chart. With this step, we completed the construction of our framework.

In the third stage, after using the collection inductively to develop the framework, we then used previously unseen charts from the same collection to verify whether we had reached a stable and consistent conceptualization. To this end, two authors (A1 and A2) annotated a subset of 60 randomly selected examples independently, using a refined scheme to label each chart according to \textit{data pattern} (marking each example with one or a combination of data patterns), \textit{evidence structure} (marking each example with all possible combinations of presence or absence of a cause or an effect), and \textit{chart type} (labeling each example with common chart types---bar charts, line charts, maps, and scatter plots---and including a note field to document any visual representations that fall outside these formats). We used Cohen's kappa ($\kappa$) to measure inter-rater reliability \cite{cohen1960coefficient} and obtained the following results. For evidence structure: $\kappa$ = 0.79, 60 valid pairs, 83.3\% raw agreement. For data patterns: $\kappa$ = 0.77, 53 valid pairs, 84.9\% raw agreement. For chart type: $\kappa$ = 0.81, 52 valid pairs, 88.5\% raw agreement. According to Landis and Koch's benchmark scale \cite{landis1977measurement}, the results indicate substantial agreement for the dimensions measured. This level of agreement suggests that the framework can be consistently applied by different individuals to analyze the components of argumentation in causal visualizations.

In the final stage, after ensuring a consistent application of the captured concepts, one of the authors (A1) coded the remaining instances in the collection, achieving full coverage (n = 691). This last step aimed to provide a picture of how charts in practice convey causal arguments rather than to further refine the framework. The statistics presented in Section~\ref{sec:causal-vis-in-the-wild}---the distribution of the labeled factors across the whole collection---are based on a final set of 578 items, excluding those from which the annotator could not clearly extract a causal argument.

\section{A Descriptive Framework for Causal Visualization} 
\label{sec:framework}
This framework identifies and describes elements in causal arguments expressed through visualizations. This requires making explicit the elements and their features within the argumentation and the roles that chart components play in such argumentative communication.

\begin{figure}[t!]
  \centering
  \includegraphics[
    width=\columnwidth,
  ]{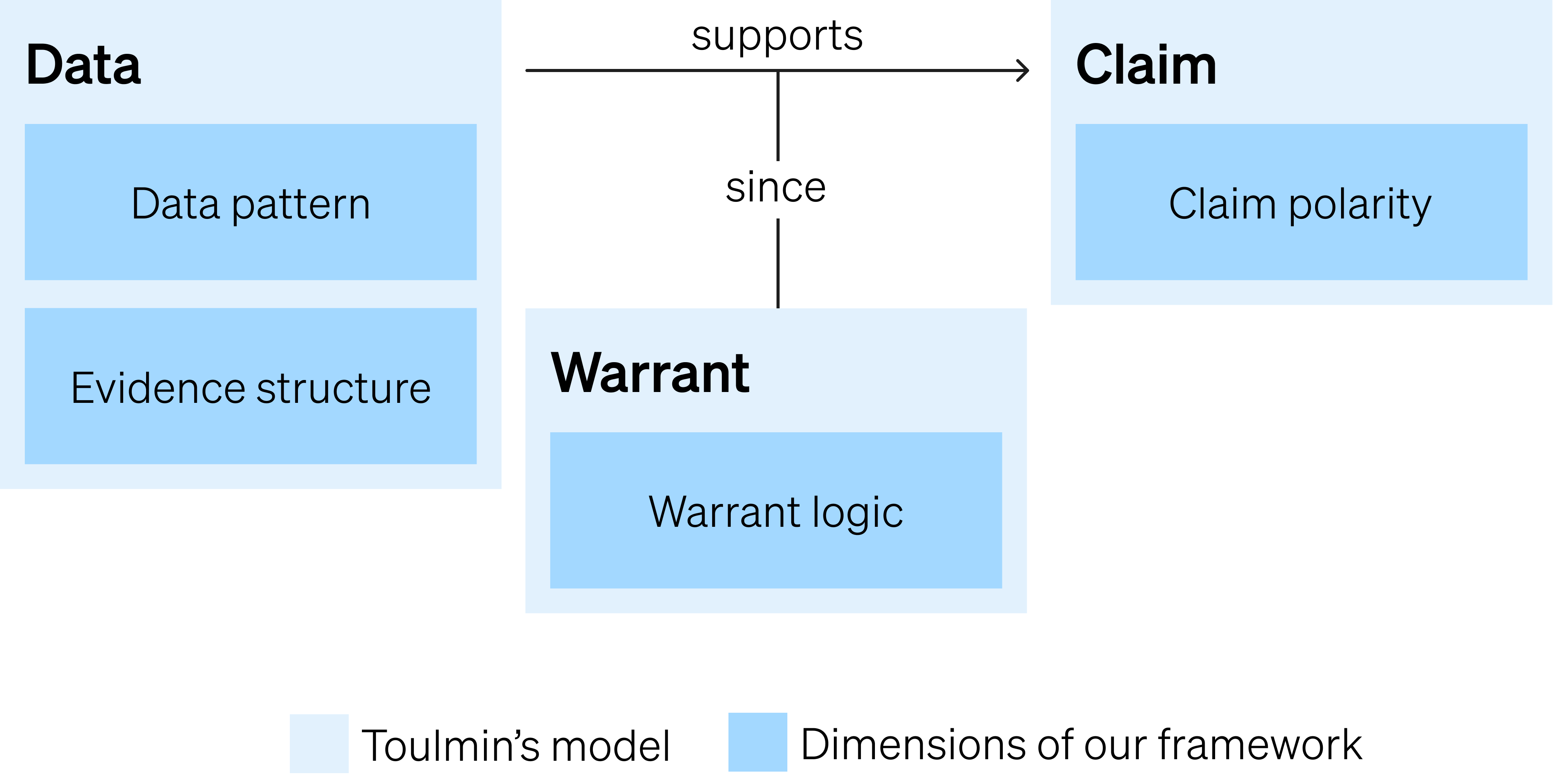}
  
  \caption{Overview of our adaptation of Toulmin’s model of argumentation. Lighter blue boxes denote the core components of Toulmin’s model, while darker blue boxes indicate the aspects captured by our framework when instantiating these components for causal visualizations.}
  
  \Description{A diagram showing our adaptation of Toulmin’s model of argumentation. Three light-blue boxes represent the model’s core elements: Data, Claim, and Warrant. Lines and arrows indicate their relationships: Data supports the Claim, while the Warrant justifies the inference from Data to Claim. Within each light-blue box, darker-blue boxes show corresponding dimensions of our framework. The Data box contains Data Pattern and Evidence Structure, the Warrant box contains Warrant Logic, and the Claim box contains Claim Polarity.}
  
  \label{fig:toulmin}
\end{figure}
\begin{figure*}[!t]
  \centering
  \includegraphics[
      width=\textwidth,
  ]{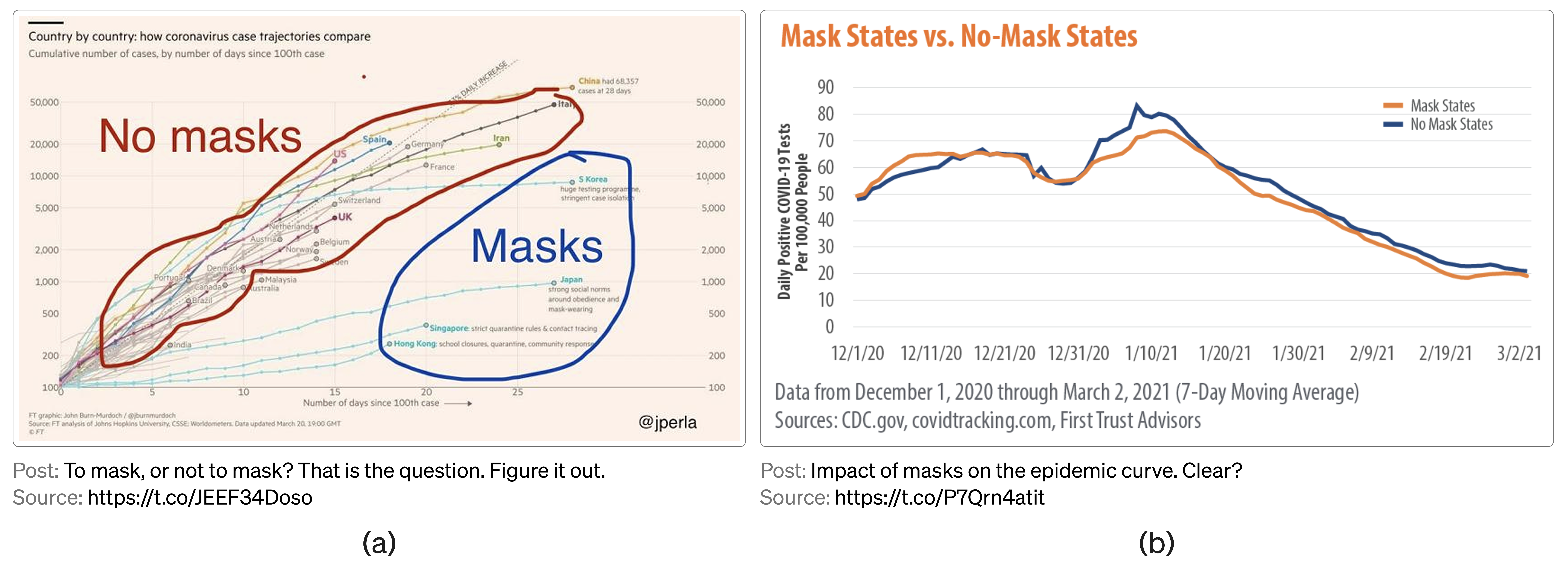}
  \caption{Two examples of condition patterns, with the causal factor (masks vs. no masks) expressed through an annotation in (a) and color encoding in (b). (a) expresses a confirmatory claim that mask mandates slowed the increase in cases, whereas (b) conveys a disconfirmatory claim suggesting the opposite.}
  \Description{Two line charts illustrating condition patterns. Figure (a) depicts cumulative COVID-19 case trajectories across countries, with red and blue hand-drawn outlines grouping countries as “No masks” and “Masks,” respectively. Figure (b) shows daily positive cases per 100,000 people over time, with an orange line representing “Mask States” and a blue line representing “No Mask States.” The two examples use different chart components (annotations in Figure (a) and visual encodings in Figure (b)) to signal mask mandates as the causal factor and convey opposing interpretations of the relationship between mask mandates and case growth.}
  \label{fig:condition}
\end{figure*}
\subsection{Argumentation components}
\label{sec:argumentation-components}
To identify the components of arguments conveyed through data visualizations, we draw on Toulmin’s model of argument, which describes how arguments are structured and evaluated in everyday reasoning, as opposed to the formal rules of symbolic logic~\cite{toulmin2003uses}. The model identifies three key elements of a general argument: a contestable \textit{claim}, \textit{data (or evidence)} on which the claim is based, and a \textit{warrant} that connects the evidence and the claim, explaining how the claim is reached from the data~\footnote{For the sake of our analysis, we excluded three components that are present in the whole model---backing, rebuttal, and qualifier.}. The core of our contribution is tailoring the model with dimensions specific to causal visualizations. Following the diagram depicted in Figure~\ref{fig:toulmin}, we characterize each element of Toulmin's model as follows:

\begin{enumerate}

\item \textbf{Claim:} The main causal claim communicated by the chart. Claims have a \textit{polarity}: they can be confirmatory, that is, intended to confirm that $C$ causes $E$, or disconfirmatory, that is, intended to disconfirm that same relationship. Claims can also vary in terms of \textit{explicitness}, that is, how explicitly the claim is communicated. A claim can be fully spelled out in text (or in speech during presentations) or be more implicit.

\item \textbf{Data:} The information depicted by the chart that forms the evidence for the causal claim. We characterize the data along two main dimensions. The first is \textit{data pattern}: specific data configurations that are derived from the data type of the putative causal factor. The second is \textit{evidence structure}, which describes the specific combinations of the presence or absence of causes and effects in the depicted data.

\item \textbf{Warrant:} The general rule and inference step that justifies moving from the data to the claim. In our case, this is a description of the main inferential step that connects the evidence structure to the claim via a specific \textit{warrant logic} and \textit{warrant template}.

\end{enumerate}

In the following subsections, we describe these elements and their connections in more detail.

\subsubsection{Claim (Polarity)}
The claim is the causal conclusion or assertion proposed by the chart. Claims have a \textit{polarity} that defines their main purpose: confirmatory claims aim to confirm a causal relationship, and disconfirmatory claims aim to disconfirm a causal relationship. For example, both Figure~\ref{fig:condition}(a) and (b) address the relationship between mask mandates and the number of COVID-19 cases. While Figure~\ref{fig:condition}(a) suggests that mask mandates were effective in curbing the increase in cases, Figure~\ref{fig:condition}(b) argues that they did not play a role.

An important property of charts is that, given their graphical nature, they do not always spell out the causal claim explicitly but are often suggestive of the claim~\cite{oestermeier2000verbal}. For example, a chart may not include any text that explicitly states that a given effect is caused by a depicted cause, but the graphical configuration and the annotations may very strongly suggest such a relationship. Figure~\ref{fig:condition} (a) is a very good example of a chart with a strong causal rhetoric that does not spell out causality explicitly. For anyone familiar with the topic, the causal association between masks and cases becomes immediately apparent. 

\subsubsection{Data (Patterns and Evidence Structure)}
\label{sec:data-patterns-evidence-structure}
Causal visualizations tend to have a finite set of prototypical data configurations that we call \textit{data patterns}. These configurations characterize the data structures observed in a causal visualization and describe how the variables identified in the data map to the putative cause of the observed effects. The patterns can be used to argue either for the presence or the absence of an effect. We built the data patterns by drawing on our third author's two visualization newsletter articles~\cite{bertini2023implied, bertini2025illusion}, as well as a thorough analysis of the Twitter collection. The final set of patterns includes four types, which we exemplify with short examples taken from the COVID-19 scenario:

\begin{itemize}

\item \textbf{Event}: The data involves a temporal attribute that splits the data into before and after an event has occurred. The event is deemed the putative cause of the effects observed in the data after the event (e.g., the change in the number of cases after a vaccine is introduced in a specific region).

\item \textbf{Condition}: The data involves a binary attribute that splits the data into groups representing the presence or absence of a given condition. The condition is deemed the putative cause of the observed effects across groups (e.g., comparing case trends between countries that adopted and did not adopt vaccination).

\item \textbf{Correlation}: The data involves a quantitative attribute representing the putative cause of the effects observed in one or more associated quantitative attributes (e.g., the change in vaccination rate and the associated number of hospitalizations and deaths).

\item \textbf{Proximity}: The data involves a spatial attribute that organizes the data according to spatial closeness to one or more locations. The locations are deemed the putative cause of the effects observed in the vicinity (e.g., proximity to borders with different vaccination policies)~\footnote{Note that proximity here refers specifically to spatial proximity and differs from the broader sense found in rhetorical theory~\cite{campbell1988philosophy}, such as nearness in time or in personal relation.}. 
            
\end{itemize}

Within the data patterns, many variations exist. For example, the event pattern can include one or multiple events; the condition pattern can use one, two, or multiple groups; the correlation pattern can reveal correlations among two or more variables; the proximity pattern can refer to one or multiple locations. Combinations of data patterns can also exist. For example, a chart can integrate two maps showing the difference between two different moments in time (event) and sets of regions that received an intervention versus those who did not receive it (condition).

It is important to clarify that the relationship between data patterns and visual representations is not uniquely determined: the same chart type can represent multiple data patterns, and a data pattern can be represented by multiple chart types.

\begin{figure}[!t]
  \centering
  \includegraphics[
    width=\columnwidth,
  ]{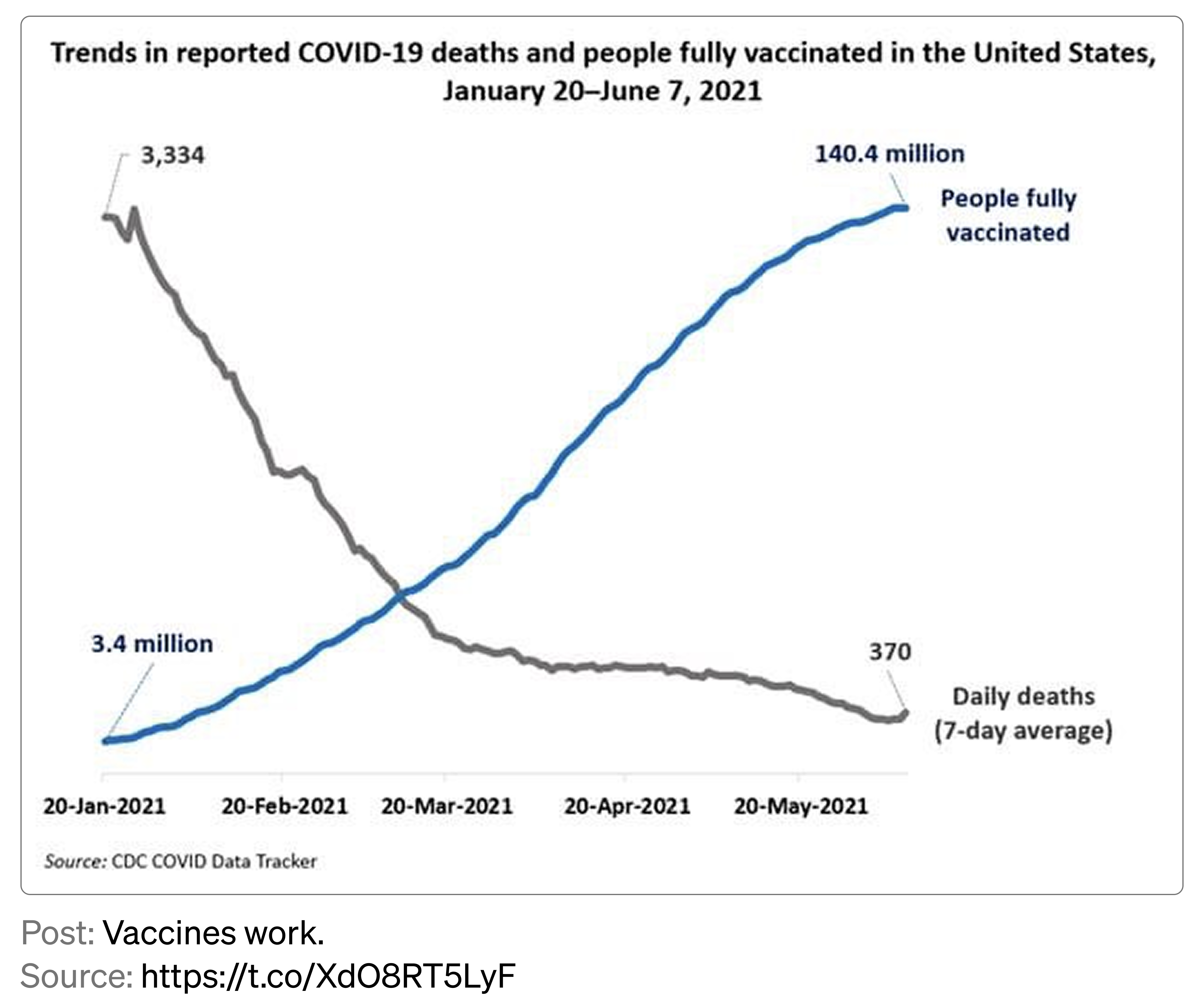}
  
  \caption{An example of a correlation pattern, with lines depicting the evidence structure (an increasing vaccinated population and declining daily deaths) and the post message explicitly stating a claim.}
  
  \Description{A line chart from a Twitter post illustrating a correlation pattern. The chart shows two trends in the United States during the first half of 2021: an increasing line representing the number of fully vaccinated people and a decreasing line representing daily deaths. The accompanying post reads, “Vaccines work.”}
  
  \label{fig:correlation}
\end{figure}
Figures~\ref{fig:teaser},~\ref{fig:condition}, and~\ref{fig:correlation} provide examples in which line charts are used to depict different data patterns. The line chart in Figure~\ref{fig:teaser} depicts the change in COVID-19 cases in relation to the occurrence of a specific event (Cummings arrived in Durham), making it an example of an event pattern. The line chart in Figure~\ref{fig:condition}(a) depicts countries with mask mandates (circled in blue) and without (circled in red) such policies, making it an example of the condition pattern. The line chart in Figure~\ref{fig:correlation} depicts the relationship between vaccination rate and daily deaths in one country, making it an example of the correlation pattern. 

\begin{figure*}[!t]
  \centering
  \includegraphics[
      width=\textwidth
  ]{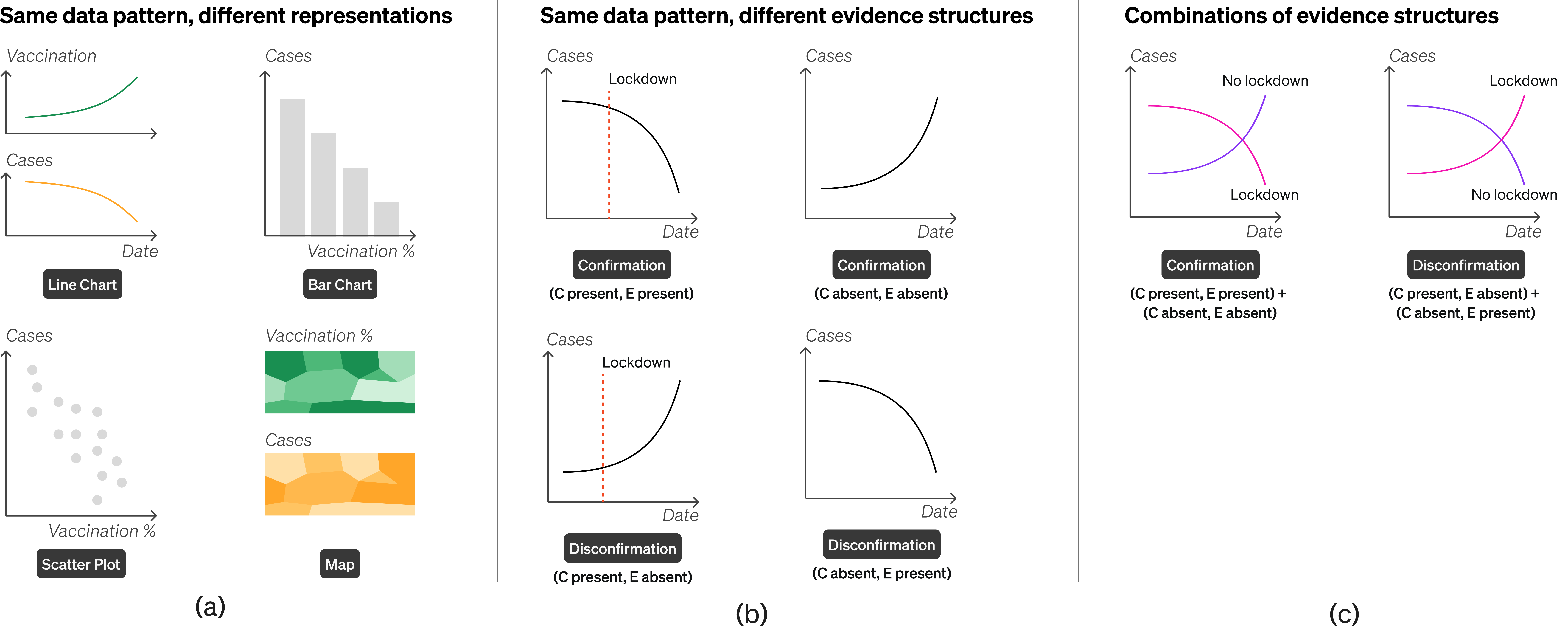}
  \caption{Mockups illustrating (a) how different chart types convey the same data pattern, with a correlation pattern as an example, (b) how four types of evidence structures are represented, exemplified by line charts depicting an event pattern, and (c) how a claim of a given polarity can be jointly supported by two evidence structures rather than by a single one.}
  
  \Description{A figure containing three sets of schematic chart mockups. Figure (a) shows  a line chart, bar chart, scatter plot and map, illustrating that the same data pattern, correlation in this exmaple, can be represented by different charts. Figure (b) presents four line charts, depicting different combination of whether a lockdown was implemented and whether the number of cases increased or decreased. It demonstrates how four evidence structures may look for the same data pattern and type of chart, using event patterns and line charts as examples in this case. Figure (c) shows two line charts, each supports a claim polarity with a combination of evidence. In the left line chart, one line shows an upward trend under the no lockdown condition while the other exhibits a downward trend under the lockdown condition. The right line chart shows the opposite pattern.}
  
  \label{fig:test}
\end{figure*}
Figure~\ref{fig:test}(a) shows a mockup we designed to illustrate how the same data patterns can be used in different charts. In this example, we selected the correlation pattern and depicted it using four chart types: line charts, bar charts, scatter plots, and maps, demonstrating that different chart types can represent instances of the same data pattern. 

While data patterns describe a specific organization of data, they do not uniquely determine whether the evidence suggests confirmation or disconfirmation. Such intent depends on whether the evidence suggests the presence or absence of causes and effects. For example, a chart showing a trend change after an event suggests that the event (cause present) had a causal effect (effect present). However, a different chart showing no change in trend (effect absent) after an event (cause present) suggests the opposite interpretation. To capture this relevant aspect, we introduce the concept of \textbf{evidence structure}~\cite{schustack1981evaluation}, which represents all possible combinations of the joint presence or absence of causes and effects. There are four possible combinations:

\begin{itemize}
    \item Joint presence of $C$ and $E$ ($C$, $E$) (\textbf{sufficient cause});
    \item Joint absence of $C$ and $E$ ($\neg\; C$, $\neg\; E$) (\textbf{necessary cause});
    \item Presence of $C$ and absence of $E$ ($C$, $\neg\; E$) (\textbf{insufficient cause});
    \item Absence of $C$ and presence of $E$ ($\neg\; C$, $E$) (\textbf{unnecessary cause}).
\end{itemize}

Figure~\ref{fig:test}(b) shows mockup line charts and hypothetical COVID-19 trends to clarify how the four types of evidence structures may look in event patterns. The first chart, at the top left, shows confirmation by sufficient cause: case counts decline after the lockdown is implemented. The one at the top right depicts confirmation by a necessary cause: cases rise without a lockdown. The one at the bottom left depicts disconfirmation by insufficient cause: cases rise despite a lockdown. The last one depicts disconfirmation by unnecessary cause: cases decline despite a lockdown not being implemented. The same logic applies to the other data patterns.

Individual charts (and the corresponding data patterns) are not limited to expressing a single evidence structure. Charts can (and often do) express multiple types of evidence structures simultaneously. For example, the condition pattern can express both sufficiency and necessity when presenting two groups with separate effects, covering at the same time the idea that the presence of a factor produces an effect and its absence does not (see Figure~\ref{fig:test}(c)). As another example, Figure~\ref{fig:condition}(b) presents an evidence structure with the orange line (labeled ``Mask States'') that suggests mask mandates helped reduce cases, whereas another evidence structure depicted by the blue line (labeled ``No Mask States'') supports the opposite. In the first example, the evidence structures support the same claim polarity, whereas in the second, they support different polarities. In cases similar to the second example, people tend to reach a disconfirmatory conclusion because the disconfirmatory evidence structure serves as a counterexample that refutes the claim.

While all data patterns are capable of expressing individual or combined evidence structures, some lend themselves more naturally to one or the other. For example, while the condition data pattern, as we just mentioned, lends itself to a combined structure, the event patterns tend to focus more often on one or the other. Evidence of this effect is shown in Section~\ref{sec:causal-vis-in-the-wild}, where we provide specific details on the frequency of these combinations we found in the Twitter collection.

\subsubsection{Warrant (Logic and Template)}

The combination of data patterns and evidence structures constitutes the foundation of the evidence produced by a chart. However, it is from these elements that viewers often (implicitly and automatically) infer a connection to the claim. A warrant in Toulmin's model is a general statement or rule that justifies the claim based on the evidence. We found that, based on the data patterns and evidence structures, we can directly identify a series of ``warrant templates'' that connect evidence and claim. 

We use the term \textit{warrant logic} to refer to the four distinct inference logics supported by each evidence structure: \textit{sufficiency} (the cause is sufficient to produce the effect), \textit{necessity} (the cause is necessary to produce the effect), \textit{insufficiency} (the cause is not sufficient to produce the effect), and \textit{unnecessity} (the cause is not necessary to produce the effect).

\begin{table*}[t]
  \centering
  \caption{Possible Configurations of Argumentation Components}
  \label{tab:causal-arguments}
  \resizebox{\textwidth}{!}{%
    \begin{tabular}{lllp{9cm}l}
      \toprule
      \textbf{Data Pattern} & \textbf{Evidence Structure} & \textbf{Warrant Logic} & \textbf{Warrant Template} & \textbf{Claim Polarity} \\
      \midrule
      Event     & (C, E)                         & sufficiency   & C causes E because E is observed following the occurrence of C & confirmation    \\
      Event     & ($\neg$ C, $\neg$ E)           & necessity     & C causes E because E is absent when C is absent & confirmation    \\
      Event     & (C, $\neg$ E)                  & insufficiency & C does not cause E because E does not occur despite the presence of C & disconfirmation \\
      Event     & ($\neg$ C, E)                  & unnecessity   & C does not cause E because E occurs in the absence of C & disconfirmation \\
      
      \addlinespace[1em]
     
      Condition & (C, E)                         & sufficiency   & C causes E because entities with C exhibit E & confirmation    \\
      Condition & ($\neg$ C, $\neg$ E)           & necessity     & C causes E because entities without C do not exhibit E & confirmation    \\
      Condition & (C, $\neg$ E)                  & insufficiency & C does not cause E because some entities with C do not exhibit E & disconfirmation \\
      Condition & ($\neg$ C, E)                  & unnecessity   & C does not cause E because some entities exhibit E without C & disconfirmation \\
      
      \addlinespace[1em]
      
      Correlation & (C, E)                       & sufficiency   & C causes E because E varies systematically with C & confirmation    \\
      Correlation & ($\neg$ C, $\neg$ E)         & necessity     & C causes E because E varies with C, or both remain unchanged & confirmation    \\
      Correlation & (C, $\neg$ E)                & insufficiency & C does not cause E because E does not vary with C & disconfirmation \\
      Correlation & ($\neg$ C, E)                & unnecessity   & C does not cause E because E varies independently of C & disconfirmation \\
      
      \addlinespace[1em]
  
      Proximity & (C, E)                         & sufficiency   & C causes E because observations near C exhibit E & confirmation    \\
      Proximity & ($\neg$ C, $\neg$ E)           & necessity     & C causes E because only observations near C exhibit E & confirmation    \\
      Proximity & (C, $\neg$ E)                  & insufficiency & C does not cause E because E is not observed near C & disconfirmation \\
      Proximity & ($\neg$ C, E)                  & unnecessity   & C does not cause E because E occurs far from C & disconfirmation \\
      \bottomrule
    \end{tabular}%
  }
\end{table*}
For each combination of data pattern and evidence structure, we can spell out the main type of inference underlying each chart. We call this element a \textit{warrant template} to illustrate the fact that every combination of data pattern and evidence structure leads to a templatized version of a warrant. Table~\ref{tab:causal-arguments} provides the complete set of inferences that can be produced with all possible combinations.

\subsubsection{Identifying inferential gaps}
\label{sec:conflation}
Beyond their descriptive role, argumentation components can also support evaluation. For example, the identification of evidence structures and warrant logics enables us to evaluate causal charts according to the logical soundness of the claim. More precisely, these components can be used to identify gaps between what is claimed in the chart and what can be inferred from the data. We have four possible gaps, which we illustrate using the event pattern shown in Figure~\ref{fig:test}(b):

\begin{itemize}
    \item \textbf{Conflating sufficiency with necessity:} Observing an effect after an event takes place may induce the viewer to erroneously infer that the cause is not only sufficient but also necessary. For example, a chart showing a decline in cases after a lockdown can induce readers to erroneously infer that "\textit{lockdowns are necessary to obtain a decline in cases.}''
    \item \textbf{Conflating necessity with sufficiency:} Observing the \textit{absence} of an effect when a cause is \textit{not} present may induce the viewer to erroneously infer that the cause is not only necessary but also sufficient. For example, a chart showing an increase in cases without a lockdown can induce readers to erroneously infer that "\textit{lockdowns would be enough to obtain a decline in cases.}" (i.e., that the lockdown alone would produce the effect)
    \item \textbf{Conflating insufficiency with unnecessity:} Observing the \textit{absence} of effect when a cause is present may induce the viewer to erroneously infer that the cause is not only insufficient but also unnecessary to see an effect. For example, a chart showing an increase in cases after a lockdown can induce readers to erroneously infer that "\textit{lockdowns are not necessary to obtain a decline in cases.}"
    \item \textbf{Conflating unnecessity with insufficiency:} Observing the \textit{presence} of effect when a cause is \textit{not} present may induce the viewer to erroneously infer that the cause is not only unnecessary but also insufficient to see an effect. For example, a chart showing a decrease in cases without a lockdown can induce readers to erroneously infer that "\textit{lockdowns are not enough to obtain a decline in cases.}"
\end{itemize}

In each case, the error consists of treating evidence that supports a claim about one dimension of causation as though it established a claim about the other.

In the Twitter collection, we found many instances of charts that depict only one dimension of causation. While a rigorous study of inferential gaps is beyond the scope of this paper, we found anecdotal evidence that such a problem exists in practice. Twitter post authors often signal a faulty interpretation of messages that depict only one dimension of causation. The ubiquity of these effects is also corroborated by various psychological experiments demonstrating that people often conflate one type of evidence with another~\cite{thompson1995conditional, yoshihara2018necessary}.

\subsection{Chart Components}
\label{sec:chart_components}
The previous section examined different types of causal arguments conveyed through visualizations. In this section, we turn to the structure of causal charts, exploring how these causal arguments are realized through combinations of chart components. We start by identifying three types of chart components and their characteristics, followed by examining how they convey evidence structures, data patterns, and claims in subsections.

Our investigation identifies three types of chart components: (1) \textbf{visual encodings}, the graphical objects (and their properties) that depict data objects and values together with their peripheral elements, such as axes and legends, that are necessary to make sense of the graphical objects; (2) \textbf{annotations}, a combination of graphical and textual elements layered on top of visual encodings, providing essential causal information or playing a supplementary role in directing attention and describing features of visual encodings. The vast majority of annotations consist of both a graphical mark and a textual label. However, there are also cases where an annotation contains only a graphical mark, with its meaning supplied by the accompanying text in the textual description (an instance of cross-component dependency). Annotations can also be based only on text, without graphical marks, placed next to the elements they refer to; and (3) \textbf{textual descriptions}, verbal narratives that surround a chart and provide supplementary information to aid with comprehension and, often, to provide a specific interpretive lens. Textual descriptions include titles, captions, and commentary, such as the messages authored in our social media corpus. 

These three chart components communicate causal information by providing ``cues'' that steer viewers toward a causal reading of the depicted data. Cues may be visual, working mainly at the perceptual level, or verbal, operating mainly at the linguistic level. For example, visual encodings primarily provide visual cues that can depict both causal factors and observed outcomes and may imply cause-and-effect relationships through graphical configurations (see Section~\ref{sec:how_chart_components_communicate_claims} for details). Visual encodings also contain verbal cues, such as axes and legends, whose primary function is to label visual elements and clarify what they represent. These verbal cues are therefore not intended to express causal claims. Annotations can also provide both visual and verbal cues. When conveying causal factors, visual cues can mark locations or occurrences of events as hypothesized causes, while accompanying verbal cues provide supplementary information. When conveying observed outcomes, visual cues usually highlight specific visual features and provide corresponding comments or descriptions. When communicating causal claims, visual cues may be part of the graphical configurations that imply causal links, whereas verbal cues can explicitly state such claims, much like textual descriptions. Finally, textual descriptions provide only verbal cues that can describe all argumentation elements.

\subsubsection{How chart components convey evidence structures}
Examining the many examples contained in our collection, we found that merely presenting a complete \textit{evidence structure}---which at least entails a causal factor and an observed outcome---is often sufficient to evoke a causal interpretation. This means that a causal chart should, at minimum, depict an effect and help identify a cause. Although a causal link between them is integral to causal reasoning, it does not necessarily need to be expressed verbally in charts, as viewers can often spontaneously connect the two based on the visual cue of the graphical configuration and their prior knowledge~\cite{shanks1991similarities}. For example, Figure~\ref{fig:condition}(a) shows how COVID case numbers evolve (the observed outcomes) and the implementation of different mask policies (the causal factor) across different countries. Although the author does not explicitly state that mask mandates led to the slower increase in cases, viewers can naturally infer this relationship from the juxtaposition of these two pieces of information.

In general, multiple chart components can contribute to depicting causes and outcomes, often playing mutually reinforcing roles (e.g., an annotation around a specific cause or effect that the textual descriptions mention to describe a causal relationship). To capture the difference between necessary and optional chart components in a given context, we define the concept of \textit{minimal configuration}: a configuration in which removing any existing component results in a chart that no longer induces a causal reading.

Defining such configurations helps us better understand the role of chart components in a given setting. It helps distinguish elements essential to constructing a causal reading from those that play a reinforcing or explanatory role.

\begin{figure*}[!t]
  \centering
  \includegraphics[
      width=\textwidth,
  ]{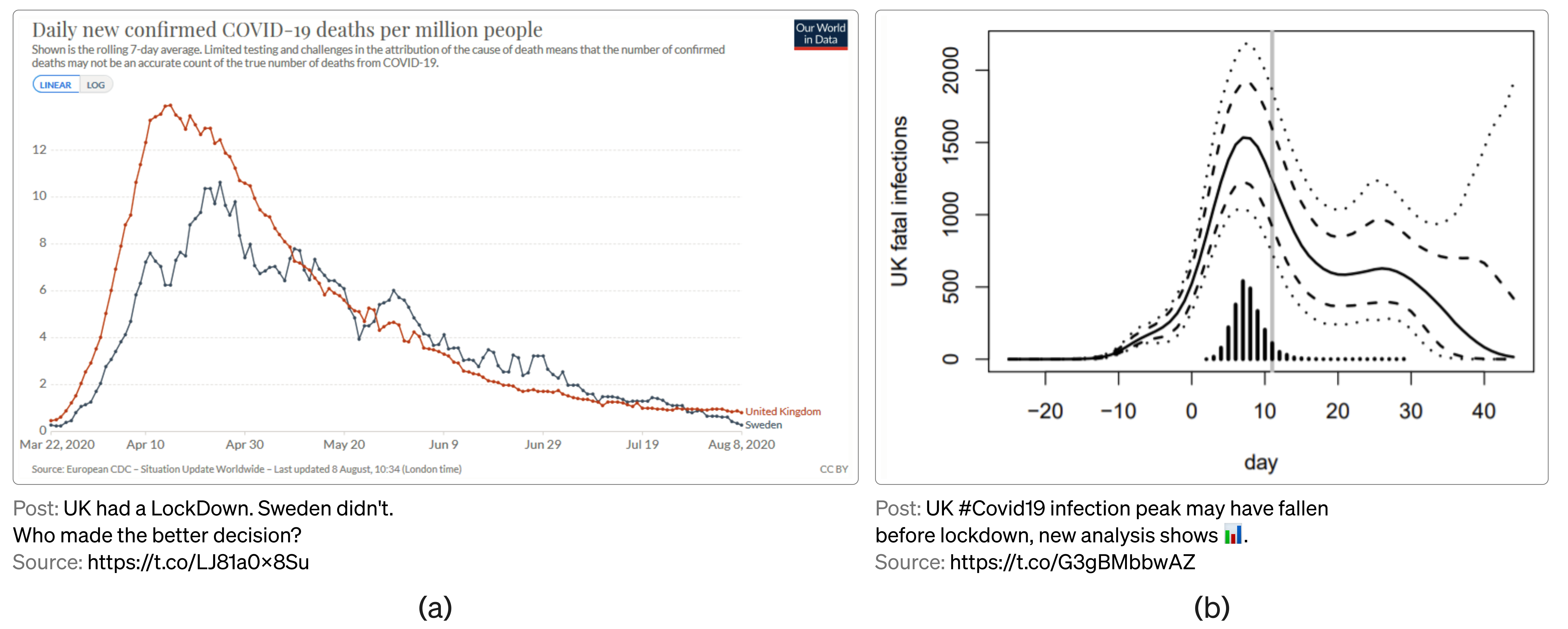}
  \caption{Examples of two ways to communicate a causal factor. In (a), the causal factor (lockdown vs. no lockdown) is mentioned in the caption. In (b), it is conveyed through a combination of an annotation marking a specific point in time and a caption clarifying what the annotation means.}
  
  \Description{This figure contains two examples from Twitter. The line chart on the left shows daily new confirmed COVID-19 deaths per million people from March 22 to August 8, 2020, in the United Kingdom, shown a in red line, and Sweden, shown in a dark blue line. The two lines follow similar trajectories, first rising and then declining. The accompanying post reads, ``UK had a lockdown. Sweden didn’t.'' The chart on the right shows UK fatal infections over time using multiple lines and bars overlaid in the same graphic space, showing a similar bell-shaped pattern. A vertical line marks a point in time after the decline has begun. The accompanying post reads, ``UK Covid-19 infection peak may have fallen before lockdown, new analysis shows.''}
  
  \label{fig:synergy}
\end{figure*}

A minimal configuration combines one or two types of chart components that depict a causal factor and an outcome. The outcome is virtually always depicted by a visual encoding (in fact, only 2 out of 578 annotated examples in our collection did not use visual encoding for the outcome). This is because depicting the outcomes requires representing variations in data values, typically through variations in the magnitude of visual properties (e.g., length, area, slope, color intensity). For example, a change in slope of a line chart after an event, different bar lengths representing different conditions, and variation in color intensity in a choropleth map before and after an intervention. In contrast, the causal factor can be communicated in a variety of ways: (1) through visual encodings (e.g., Figure~\ref{fig:condition}(b) uses color to distinguish between states with or without mask mandates as the causal factor), (2) through annotations (e.g., Figure~\ref{fig:teaser} includes an annotation marking Cummings's arrival as the putative cause), (3) through textual descriptions in those cases when neither the encoding nor the annotation includes labels that identify the cause. For example, both Figure~\ref{fig:synergy}(a) and Figure~\ref{fig:synergy}(b) depict cases in which the cause would be hard to identify without the aid of the textual description.

In practice, not all configurations are minimal, and we often observe the use of multiple components to describe a causal factor or an outcome. For example, a chart can encode the causal factor with visual encoding (e.g., using color or spatial position), annotate the data items corresponding to different levels of the causal factor, and describe them in a caption. In particular, annotations and textual descriptions often play a valuable reinforcing, guiding, or explanatory role, even when they are not strictly necessary to induce a causal reading.

\subsubsection{How chart components express data patterns}
Data patterns characterize different types of causal factors through the lens of data types, which are closely related to how a chart is constructed. At a general level, data patterns are associated with the choice of chart type (e.g., proximity patterns can only be depicted in maps or other spatial representations). At a more granular level, different data patterns exhibit varying affinities with specific chart components. The following paragraphs elaborate on these differences by examining how the essential information in each data pattern is represented visually and how the respective affordances of visual encodings and annotations make them more or less suited to particular patterns.

In \textbf{event patterns}, the cause is depicted either by marking a specific point in time or by juxtaposing visual depictions that represent the before and after of an event (e.g., two juxtaposed maps). Visual encodings rarely provide such indications, as they are generally used to represent variables, whereas annotations are more commonly used to mark the time when one or more events occurred. In \textbf{condition patterns}, the cause is depicted through grouping, where each group represents objects that share one property deemed causative of the effect. Visual encodings typically achieve such grouping through spatial aggregation or shared graphical properties such as color or texture (see Figure~\ref{fig:condition}(b)), but more generally, any grouping feature can achieve the same effect. For example, annotations can be employed in place of or in addition to visual encodings to visually separate data items into groups. In Figure~\ref{fig:condition}(a), two groups of countries are circled with annotations to distinguish between countries with and without mask use. In \textbf{correlation patterns}, two (or more) quantitative measures are juxtaposed to depict their covariation. For this reason, this pattern can only be accommodated by charts capable of presenting two quantities at once (e.g., scatter plots) or by small-multiple charts, each depicting a separate quantity (e.g., juxtaposed maps or line charts). In \textbf{proximity patterns}, locations on a spatial representation are characterized by an attribute, such as an event or a categorical property, posited as causally responsible for the observed effect. Similar to event patterns, locations on a map need to be depicted by specific markers (e.g., dots or icons), so annotations often play a major role by marking specific locations or areas with geolocated markers.

Compared to visual encodings and annotations, which each have their own constraints in conveying specific data patterns, textual descriptions can describe causal factors across all data patterns. However, they become indispensable only when the other two types of chart components are absent in expressing the causal factor. For instance, Figure~\ref{fig:synergy}(a) contains no visual encoding or annotation that signals a cause, and it would not readily invite a causal reading without the message mentioning the different policies implemented by the two countries shown in the chart.

\subsubsection{How chart components communicate claims}
\label{sec:how_chart_components_communicate_claims}
Causal claims can be communicated either explicitly or implicitly in charts. Explicit claims are possible only through verbal means, primarily through textual descriptions and, potentially---though we did not observe such cases in our collection---through verbal cues in annotations. For example, Figure~\ref{fig:teaser} argues that Cummings's arrival in Durham caused more deaths there and Figure~\ref{fig:correlation} explicitly states that ``Vaccines work [to reduce deaths].'' Beyond articulating causal claims, verbal cues offered by textual descriptions and annotations can also invite reflections on them, such as suggesting multiple causes (e.g., ``Low vaccination rates and anti-mask sentiment kill.''), or providing alternative explanations (e.g., ``Vaccines do not stop Covid. Seasonality does.'').

In comparison, visual encodings or annotations cannot explicitly spell out causal links between variables. However, when these depictions are pieced together, they implicitly evoke causal claims in the reader's mind. While this mechanism and its manifestations need to be studied more formally in future empirical studies, we found several examples in which such an effect seems to take place.

For instance, Figure~\ref{fig:teaser} shows a graphical configuration in which a drastic change in a line mark happens right after an annotation marking the occurrence of something. Figure~\ref{fig:condition}(a) and (b) present a graphical configuration in which data objects in different groups elicit different trends. Furthermore, Figure~\ref{fig:correlation} demonstrates a graphical configuration in which two lines covary systematically, and similarly, a graphical configuration could be two choropleth maps showing systematic color intensity across regions.

\section{Causal Visualizations in the Wild}
\label{sec:causal-vis-in-the-wild}

As described in Section~\ref{sec:method}, one author coded the full collection, yielding a final set of 578 examples. This section reports the resulting distributions to provide a picture of how charts are used to convey causal arguments in the corpus.

\begin{table*}[!t]
  \centering
  \caption{Frequency Distributions of Coded Examples (n = 578) by (a) Evidence Structure, (b) Data Pattern, and (c) Chart Type}
  \label{tab:frequency}
  \resizebox{\textwidth}{!}{%
  \small
  \begin{tabular}[t]{lrr}
    \toprule
    \textbf{Evidence structures} (n=578) & \textbf{Count} & \textbf{\%} \\
    \midrule
    \textit{Confirmatory evidence} & \textit{279} & \textit{48.3\%} \\
    \cmidrule(l){1-3}
    \quad Confirmation (C, E)                                    & 141 & 24.4\% \\
    \quad Confirmation ($\neg$ C, $\neg$ E)                      & 28 &  4.8\% \\
    \quad Confirmation (C, E) + Confirmation ($\neg$ C, $\neg$ E) & 110 & 19.0\% \\
    \addlinespace
    \textit{Disconfirmatory evidence} & \textit{299} & \textit{51.7\%} \\
    \cmidrule(l){1-3}
    \quad Disconfirmation (C, $\neg$ E)                          & 137 & 23.7\% \\
    \quad Disconfirmation ($\neg$ C, E)                          & 120 & 20.8\% \\
    \quad Disconfirmation (C, $\neg$ E) + Disconfirmation ($\neg$ C, E) & 42 & 7.3\% \\
    \bottomrule
  \end{tabular}%
  \hspace{2em}%
  \begin{tabular}[t]{lrr}
    \toprule
    \textbf{Data patterns} (n=578) & \textbf{Count} & \textbf{\%} \\
    \midrule
    Condition               & 342 & 59.2\% \\
    Event                   &  142 & 24.6\% \\
    Correlation             &  68 & 11.8\% \\
    Condition + Event       &   15 &  2.6\% \\
    Condition + Correlation &   8 &  1.4\% \\
    Event + Correlation     &   3 &  0.5\% \\
    \bottomrule
  \end{tabular}%
  \hspace{2em}%
  \begin{tabular}[t]{lrr}
    \toprule
    \textbf{Chart types} (n=578) & \textbf{Count} & \textbf{\%} \\
    \midrule
    Line chart              & 367 & 63.5\% \\
    Bar chart               &  88 & 15.2\% \\
    Bar chart + Line chart  &  88 & 15.2\% \\
    Map                     &  17 &  2.9\% \\
    Scatter plot            &   8 &  1.4\% \\
    Other                   &   10 & 1.7\% \\
    \bottomrule
  \end{tabular}%
  }%
  \\[6pt]
  \hspace*{0.15\textwidth}(a)\hfill(b)\hfill(c)\hspace*{0.15\textwidth}
\end{table*}

Table~\ref{tab:frequency}(a) presents the frequency distribution of six types of evidence structures (four individual types and two combined types), illustrating a balanced split between confirmatory (48.3\%) and disconfirmatory (51.7\%) evidence. An asymmetry exists between the frequency of confirmation by sufficiency ($C$, $E$) (24.4\%) and confirmation by necessity ($\neg\; C$, $\neg\; E$) (4.8\%). This mirrors the \textit{positive-test strategy}~\cite{mandel1998integration, mandel2009weightinga}, whereby people are inclined to assign greater weight to information that is consistent with the hypothesized cause or target effect. When judging confirmatory claims such as "lockdowns reduce COVID cases", people tend to seek evidence of a lockdown followed by a decline ($C$, $E$), even though the absence of a lockdown with rising cases ($\neg\; C$, $\neg\; E$) supports the same claim.

Similarly, in a disconfirmatory claim such as ``lockdowns do not lead to a reduction in COVID cases,'' the hypothesized cause is again the implementation of a lockdown, but the expected effect is the absence of a reduction in cases. People therefore tend to rely on the evidence structure ($C$, $\neg\; E$), which helps explain the asymmetry between disconfirmation by insufficiency ($C$, $\neg\; E$) (23.7\%) and disconfirmation by unnecessity ($\neg\; C$, $E$) (20.8\%). Consistent with the positive-test strategy account mentioned above, another study reveals that participants predominantly and consistently selected a single counterexample of the form ($C$, $\neg\; E$), rather than ($\neg\; C$, $E$), as the most decisive and sufficient refutation of a causal claim, across multiple experimental settings \cite{frosch2011everyday}. This provides additional experimental support for the observed asymmetry in disconfirmatory evidence and also helps explain why combined disconfirmatory evidence ($C$, $\neg\; E$ \& $\neg\; C$, $E$) is considerably less frequent than combined confirmatory evidence ($C$, $E$ \& $\neg\; C$, $\neg\; E$). For confirmation, combining both types of evidence logically creates a stronger argumentative move than using either alone. In contrast, for disconfirmation, a single counterexample already crosses the threshold for negating a claim, making the addition of a second type of evidence less reinforcing \cite{popper2010logic}. 

Table~\ref{tab:frequency}(b) shows the frequency distribution of data patterns. Condition and event patterns are the most frequent (59.2\% and 24.6\%, respectively). This is likely due to specific characteristics of the COVID-19 context: most examples in the collection either compare regions that adopted or did not adopt certain restrictions (condition pattern) or depict the outcomes of policies, such as lockdowns and mask mandates, by comparing trends before and after their interventions (event pattern). In contrast, topics involving two quantitative measures---such as the relationship between vaccination rates and case numbers---are less common, and the correlation pattern is therefore infrequent. This trend primarily reflects the characteristics of this specific collection and may not be generalizable to other domains or discussion contexts. Notably, although we identified proximity as a data pattern in our framework, exemplified by John Snow's classic cholera map~\cite{snow2020mode}, we did not observe any instances of it in the Twitter dataset. This is because there are no examples in the collection discussing the relationship between specific locations and other phenomena, such as virus transmission. However, instances outside the collection do exhibit this pattern, for example by depicting specific locations as epicenters of viral spread~\cite{zimmer2022new}, suggesting that it remains a relevant characterization of data patterns in general.

Table~\ref{tab:frequency}(c) illustrates the frequency distribution of chart types. The distribution is heavily skewed toward line charts (63.5\%), which is expected given that most of the COVID-related data is temporal in nature. However, the relatively low presence of scatter plots is somewhat surprising. Before analyzing the collection, we expected scatter plots to be more frequent, as they are often used to argue causality from correlation. This result may be due to the specifics of this collection, where the comparison of two measures is less frequent than other data patterns.

\begin{figure*}[!t]
    \centering 
    \includegraphics[
      width=\textwidth,
      alt={}
    ]{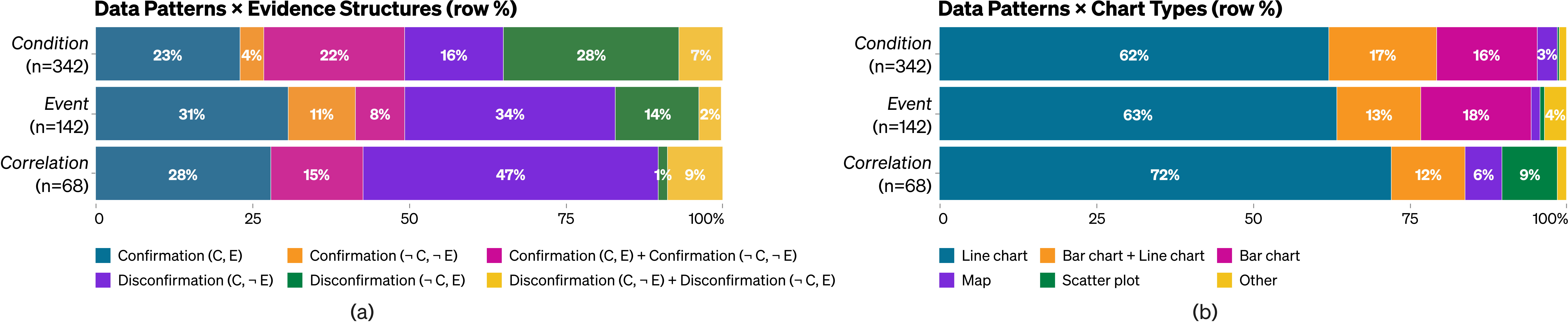}

    \captionsetup{
    }
    \caption{%
    The co-occurrence of (a) data patterns and evidence structures and (b) data patterns and chart types. %
    }

    \Description{This figure contains two stacked bar charts. The left one presents the distribution of six evidence structures across three data patterns---namely, condition pattern, event pattern, and correlation pattern. The right one presents the distribution of six chart types across the same three data patterns.}
    
    \label{fig:stacked_bar_charts}
\end{figure*}
Figure~\ref{fig:stacked_bar_charts}(a) presents the cross-tabulation of data patterns and evidence structures. This helps us identify which evidence structures are more common across different data patterns. In the event pattern, confirmation by sufficiency ($C$, $E$) and disconfirmation by insufficiency ($C$, $\neg\; E$) are predominant. A typical argument of these configurations is: ``Lockdowns (or other types of restrictions) are effective (or ineffective), because cases decrease (or increase) after their implementation.'' Event patterns also tend to pair up with individual evidence types, rather than combined ones. This contrasts with the condition and correlation patterns, which more often incorporate combined evidence. This difference follows from the inherent structure of each pattern. The condition pattern naturally accommodates combined evidence, because it typically presents side-by-side contrasting groups ($C$ and $\neg\; C$)---comparing trends associated with the presence and the absence of the cause. To achieve the same, event and correlation patterns require more specific configurations. For instance, an event pattern needs to involve multiple events within the same data entity (e.g., cases in a region declined after a lockdown was imposed and then rose again after it was lifted), while a correlation pattern needs to capture both upward and downward changes (e.g., case numbers fell as drug usage rose, then rebounded as usage dropped).

Figure~\ref{fig:stacked_bar_charts}(b) shows the cross-tabulation of data patterns and chart types. Consistent with the frequencies reported in Table~\ref{tab:frequency}(c), line charts are the most common chart type and are relatively evenly distributed across data patterns. Interestingly, although both bar charts and maps can be used to depict all three data patterns, the former are absent from the correlation pattern, and the latter is also somewhat more frequent in the same pattern. Relatively more other types of charts appear in event patterns. For example, this class contains a dendrogram depicting viral mutations, along with an annotation marking the introduction of vaccines, thereby suggesting a possible influence of vaccination on subsequent mutation patterns.

\section{Discussion}
\label{sec:discussion}

\subsection{Using the framework for evaluation and design}
\label{sec:using_the_framework_for_evaludation_and_design}

We envision two groups of users. Consider fact-checkers and journalists deciding whether to amplify, challenge, or set aside a chart circulating on social media. The judgment they need to make is whether the chart's causal claim is warranted by the evidence it presents. Without a structure and a shared vocabulary, this judgment tends to collapse into an undifferentiated charge that a chart is ``misleading,'' which is hard to justify or explain to readers. Now consider information designers, such as newsroom graphics designers or public-health communication teams, who seek to communicate observational findings and want to be honest about how far they reach. Their task is not to avoid a causal reading altogether, which charts can rarely do, but to decide where to place qualifications and how to mitigate causal misinterpretation through design choices. The paragraphs below describe how each part of the framework supports these tasks, beginning with evaluation.

\textit{Claim polarity} helps distinguish between two fundamentally different cases: confirmation and disconfirmation. A causal visualization that presents a disconfirmatory claim with a credible counterexample is more logically warranted than one with a confirmatory claim. For instance, Figure~\ref{fig:correlation} presents a confirmatory claim based on a ($C$, $E$) structure, whereas Figure~\ref{fig:synergy}(b) presents a disconfirmatory claim based on a ($\neg\; C$, $E$) structure. Although each relies on a single evidence structure, the latter is relatively more logically warranted. This is because of a logical asymmetry between claim polarities: disconfirming (falsifying) a causal relationship typically requires only one piece of evidence to refute a claim, whereas confirming (verifying) is always tentative regardless of the amount of evidence. Popper \cite{popper2010logic} illustrates this idea with his classic example of falsification logic: "No matter how many instances of white swans we may have observed, this does not justify the conclusion that all swans are white." In contrast, observing a single non-white swan would immediately falsify the statement. 

\textit{Evidence structure} and \textit{warrant logic} help identify the conflations presented in Section~\ref{sec:conflation}. Charts that claim a cause is both necessary and sufficient (or unnecessary and insufficient) while presenting only a single evidence structure are less logically warranted than those that present both corresponding structures. For example, a chart showing that cases decrease after a lockdown is less warranted than one additionally showing that cases do not decrease without a lockdown. Importantly, this concerns logical coverage only. Presenting both structures does not by itself rule out other threats to causal validity.

Turning to design, \textit{data patterns} and associated graphical configurations help predict whether readers will interpret a chart causally (e.g., a drastic change in a line chart occurring immediately after a marked event), enabling alternative designs or mitigation interventions when the designer does not want to induce a causal interpretation or when the goal is to enable multiple interpretations.

Finally, the \textit{chart components} support the analysis of how different parts of causal charts contribute to the argument. They help designers consider all the chart components available to construct a causal chart and weigh different ways to communicate a cause. For example, Figure~\ref{fig:condition}(b), Figure~\ref{fig:condition}(a), and Figure~\ref{fig:synergy}(a) convey the causal factors using visual encodings, annotations, and textual descriptions, respectively. We hypothesize that these design choices may have different implications for causal reasoning. For instance, causal factors conveyed through visual encodings and annotations may be noticed more immediately than those conveyed through text, although this hypothesis remains to be empirically tested. If so, designers seeking to slow down hasty causal reasoning might embed the causal factor in a passage of text rather than presenting it using the other two chart components.

Although we have illustrated the framework above using examples from the collection of COVID-19-related Twitter posts containing static charts, its applicability is not inherently specific to this topic or presentation format. First, the argumentation components are topic-agnostic: they build on a general model of argumentation, which does not depend on the subject matter of a chart. Second, the framework does not rely on textual descriptions provided specifically through social media posts. Textual descriptions can come from other sources such as chart title, caption, body text in news articles, and more. Also, charts can even suggest causality without any accompanying commentary, as exemplified by Figure~\ref{fig:condition}(b). For these reasons, we expect the framework can be applied to static causal visualizations across topics, presentation formats, and information outlets.

\subsection{Using the framework for research}
Among many possible directions in this space, we identify five main avenues for future research building on this framework, centered on developing a deeper understanding of causal inference with charts and innovative solutions to improve it. 

    \subsubsection{Refining and extending the framework}
    The vocabulary developed in this work can be used to analyze and label new collections of causal charts, especially those covering other domains (e.g., climate and policy) and a broader range of chart types. Since the framework was developed based on a corpus limited to the COVID-19 context and basic chart types (e.g., line charts, bar charts, and maps), applying it more widely could further validate the framework, and extend it to capture aspects that are not currently covered. For instance, this work only covers the role of textual descriptions in constructing causal arguments and serving as a linguistic reference to other parts of the charts. There are many other relevant aspects, such as the use of causally evocative and rhetorical language.
    
    \subsubsection{Investigating causal communication on social media}
    The authors of social media posts are often not the original producers of the chart content they share. In our collection, many posts forward or screenshot existing charts and then add annotations, a comment, or both. This raises a critical distinction between whether the causal suggestion stems from the original chart alone (e.g., Figure~\ref{fig:condition}(b) and Figure~\ref{fig:correlation}) or from the additions made by the post author (e.g., Figure~\ref{fig:teaser} and Figure~\ref{fig:condition}(a)). The latter case is specific to social media and can reveal authors' intentions and behaviors when they repurpose a chart. Our framework can help make this distinction by identifying which chart components the author added and which argumentation elements those components convey. Furthermore, it lets us assess the extent to which the post author's additions contribute to the chart's causal framing. For instance, Figure~\ref{fig:condition}(b) contains all the elements needed to suggest causality, with the causal factor encoded through color and the outcome through the two lines. It would invite a causal reading even without the post author's message. In contrast, Figure~\ref{fig:condition}(a) would not readily be read causally without the annotations added by the author, as these annotations are what convey the causal factor. Future studies could apply the framework to systematically distinguish authors' additions from the original chart content and further examine how these additions contribute to causal arguments, how they modify the original message (e.g., by elaborating on, reframing, or substantially distorting it), and how and to what extent these modifications influence viewers' takeaways.

    \subsubsection{Understanding cognitive processes and developing guidelines.}
    Investigating how charts give rise to implied causality is crucial. The framework can support the design of a series of studies aimed at gaining a better understanding of this fundamental question. In particular, it provides a systematic way to consider various types of observed phenomena (data patterns) and combinations of the presence and absence of such phenomena (evidence structures) as evidence, how the evidence supports claims of two polarities through a set of warrant logics, and how these argumentation components are conveyed through combinations of chart components. Based on this space of possible causal charts, of particular interest are studies that isolate the effects of specific configurations to inform designers and evaluators with empirically grounded guidelines (e.g., the effects of data patterns, annotations, specific language used, and individual differences). Similarly, it is important to understand what makes readers “bind” the elements of the chart together and “naturally” form a causal interpretation. For example, future studies could analyze charts that contain no textual descriptions or annotations and examine which minimal configuration of elements (e.g., drawing on data patterns and semantic elements) leads readers to causal interpretations.

    \subsubsection{Designing solutions to mitigate implied causality}
    People tend to spontaneously perform causal inference from observations~\cite{weiner1985spontaneous, hassin2002spontaneous}, and often jump to conclusions too quickly~\cite{kuhn2007jumping, blanco2018illusion}. A general strategy for reducing hasty and error-prone reasoning is to slow down the pace of thinking~\cite{kahneman2013thinking, blanco2026thinking}. 
    Following this strategy, the elements of the framework can guide researchers in ideating specific interventions to mitigate implied causality. The chart components, for instance, can be targeted in isolation or in combinations as sites where interventions can be designed and tested. As an example, researchers can design and test the use of alternate language schemas in textual descriptions and annotations as ``verbal brakes''. A reference is Law et al.'s study, in which simple text warnings that correlation is not causation can lead participants to accept causal claims with more caution~\cite{law2021causal}. Similarly, researchers can design ``graphical brakes'', exemplified by Bergstrom and West's solution that rotates scatter plots by 45 degrees to disrupt viewers’ ingrained chart schema, and thereby slowing down the speed of extracting information from the scatter plots, yet this approach has not yet been empirically tested~\cite{bergstrom2018why}. Additionally, argumentation components, for instance, can help formulate critical thinking protocols, offering reasoning steps and prompts for users to reflect on the causal messages expressed through causal visualizations~\cite{hall1987simplified}.

    \subsubsection{Developing AI-assisted evaluation and explanation tools} 
    Prior studies have demonstrated the potential of large language and multimodal models to evaluate and fix misleading visualizations \cite{lo2025how, das2026misvisfix}. This framework could support the development of semi-automated, LLM-based evaluation tools tailored to causal visualizations. By providing a structured vocabulary and decomposing causal charts along specific “axes,” the framework enables more nuanced and specific instructions to AI models. This, in turn, could potentially enable them to achieve higher accuracy in diagnosing problematic causal charts (all to be verified, of course) and to output more structured explanations to users.    

    \subsection{Using the framework for education} 
    The framework can also be used for educational purposes. Its elements can help instructors organize one or more modules on causal inference with charts in a data visualization course. For example, instructors can teach students to break down causal visualizations into components, identify common issues such as unwarranted causal inference and chart configurations that naturally induce causal interpretations, and create causal visualizations that avoid these issues. In addition, instructors can encourage students to innovate design solutions by exploring different possibilities within the design space defined by combinations of options across the framework’s dimensions. By navigating this design space, instructors can further use the framework to develop specific examples and exercises tailored to different instructional needs.
\section{Limitations}
\label{sec:limitations}

Our framework has several limitations. First, it is developed from a single specific domain and setting (COVID-19 and social media). Although, as we argue in Section~\ref{sec:using_the_framework_for_evaludation_and_design}, the framework can be used seamlessly in different domains, analyzing more diverse collections could enrich and expand the framework beyond what we have observed. For example, there may be other data patterns beyond the ones we observed. Also, it remains unclear how well the framework accommodates interactive and animated visualizations, which were not part of our collection. In these settings, a causal argument may appear only shortly at a specific moment, or it may remain incomplete until user actions bring in the necessary argumentation elements. Second, it is designed to support the evaluation and design of causal arguments made with charts, not to explain how viewers interpret causal visualizations. In other words, the framework helps sanity-check whether the causal argument a chart suggests is logically sound, yet it does not account for how viewers arrive at a causal interpretation or how that interpretation is shaped by factors such as prior beliefs. Third, the framework does not yet capture other ways in which a causal interpretation may be unwarranted. For example, such issues stemming from causal structure (e.g., confounder, collider, reverse causality) ~\cite{greenland1999causal}, weight of evidence (one vs. many cases)~\cite{hernan2020causal}, bias~\cite{nieto-gutierrez2026riskofbias}, aggregation level (ecological fallacy)~\cite{robinson1950ecological, alker1965mathematics, susser1973causal}, and data quality~\cite{nieto-gutierrez2026riskofbias}. In future iterations, we will progressively integrate these other aspects into the framework.

\section{Conclusions}
\label{sec:conclusions}

To develop a structural understanding of visual representations that evoke causal interpretations, this paper conducts a qualitative content analysis of a collection of real-world examples to iteratively develop a descriptive framework. The framework identifies four features of the three argumentation components adopted from Toulmin's model, characterizing different types of causal arguments conveyed through visualizations. It also specifies three types of chart components and their roles in communicating causal arguments, elucidating how argumentation elements are realized through combinations of elements in charts. Overall, our framework offers a structural perspective and a vocabulary that are fundamental to communicating, explaining, analyzing, teaching, designing, and researching causal visualizations. Using a coding scheme informed by the framework, this work additionally applies qualitative coding to the collection of examples, providing a picture of how causal visualizations are used in the wild.

\bibliographystyle{ACM-Reference-Format}
\bibliography{references}

\end{document}